\documentclass{article}

\usepackage[final, sglblindworkshop]{neurips_2026}

\usepackage[utf8]{inputenc}
\usepackage[T1]{fontenc}
\usepackage{hyperref}
\usepackage{url}
\usepackage{booktabs}
\usepackage{array}
\usepackage{enumitem}
\usepackage{amsfonts}
\usepackage{amsmath}
\usepackage{nicefrac}
\usepackage{microtype}
\usepackage{xcolor}
\usepackage{graphicx}
\usepackage{tikz}
\usepackage{todonotes}
\usepackage{subcaption}
 
\newcommand{\yesno}[0]{\texttt{Yes/No} }
\usetikzlibrary{arrows.meta, positioning, shapes.geometric, calc, fit, backgrounds, shadows.blur, decorations.pathreplacing}
\usepackage{pgfplots}
\pgfplotsset{compat=1.18}
\usepgfplotslibrary{groupplots}
\usepackage{fontawesome5}

\definecolor{sePipeline}{HTML}{2E7CE4}
\definecolor{seBenchmark}{HTML}{15A97C}
\definecolor{seEval}{HTML}{D9425A}
\definecolor{seOpus}{HTML}{1F4E79}
\definecolor{seSonnet}{HTML}{5B4E9E}
\definecolor{seHaiku}{HTML}{1F8A70}
\definecolor{seQwen}{HTML}{E58E26}
\definecolor{seInkling}{HTML}{C0392B}

\title{SiliconEye: A Multi-modal Understanding Benchmark for Hardware Design}

\workshoptitle{AI for Chip Design}

\author{
  Sriram Ranga$^{1}$,
  Mehmet Anıl Korkmaz$^{1}$,
  Aneesh Bendale$^{1, 2}$,
  Pranav Lakshminarayan$^{1}$,\\
  \textbf{Anupam Chattopadhyay$^{1, 2}$,
  Debjyoti Bhattacharjee$^{3, 4}$} \\
  $^{1}$Nanyang Technological University, Singapore \\
  $^{2}$Chipforge, Singapore \\
  $^{3}$imec, Kapeldreef 75, 3001 Leuven, Belgium \\
  $^{4}$ESAT, KU Leuven, Leuven, Belgium
}

\begin{document}
\maketitle

\begin{abstract}
Today's multi-modal models are increasingly used for assistance on a variety of hardware digital design tasks, yet they are measured almost exclusively on text-only benchmarks. 
Modern hardware implementation is difficult to interpret from code alone because its behavior spans modules and clock cycles. Block diagrams, waveforms, and state-transition graphs reveal complementary structural, temporal, and control-flow information.
Current multi-modal hardware benchmarks inadequately measure models’ ability to interpret figures from complex real-world design artifacts, particularly research papers.
In this work, we address this gap by introducing SiliconEye, a multi-modal understanding benchmark. SiliconEye offers a training dataset sourced from around 80k Verilog-primary GitHub repositories, consisting of more than 6000 relevant visual hardware design related images, tagged with relevant metadata, specification documents and research papers. Each sample in the dataset is triangulated by the design image, paper text and the reference RTL.
From these, we manually curate $100$ objectively gradable MCQ, numerical and \yesno type questions spanning block diagrams, FSMs, waveforms and other common hardware design related images. 
We compare various models under different conditions and observe that the accuracy ranges from $55\%$ for a small open source model with thinking disabled to $90\%$ for a frontier thinking-enabled model.
On heavily degraded images, models still often answer correctly, suggesting they can guess despite limited visual evidence.



%

\end{abstract}

\begin{figure}
    \centering
    \includegraphics[width=0.8\linewidth]{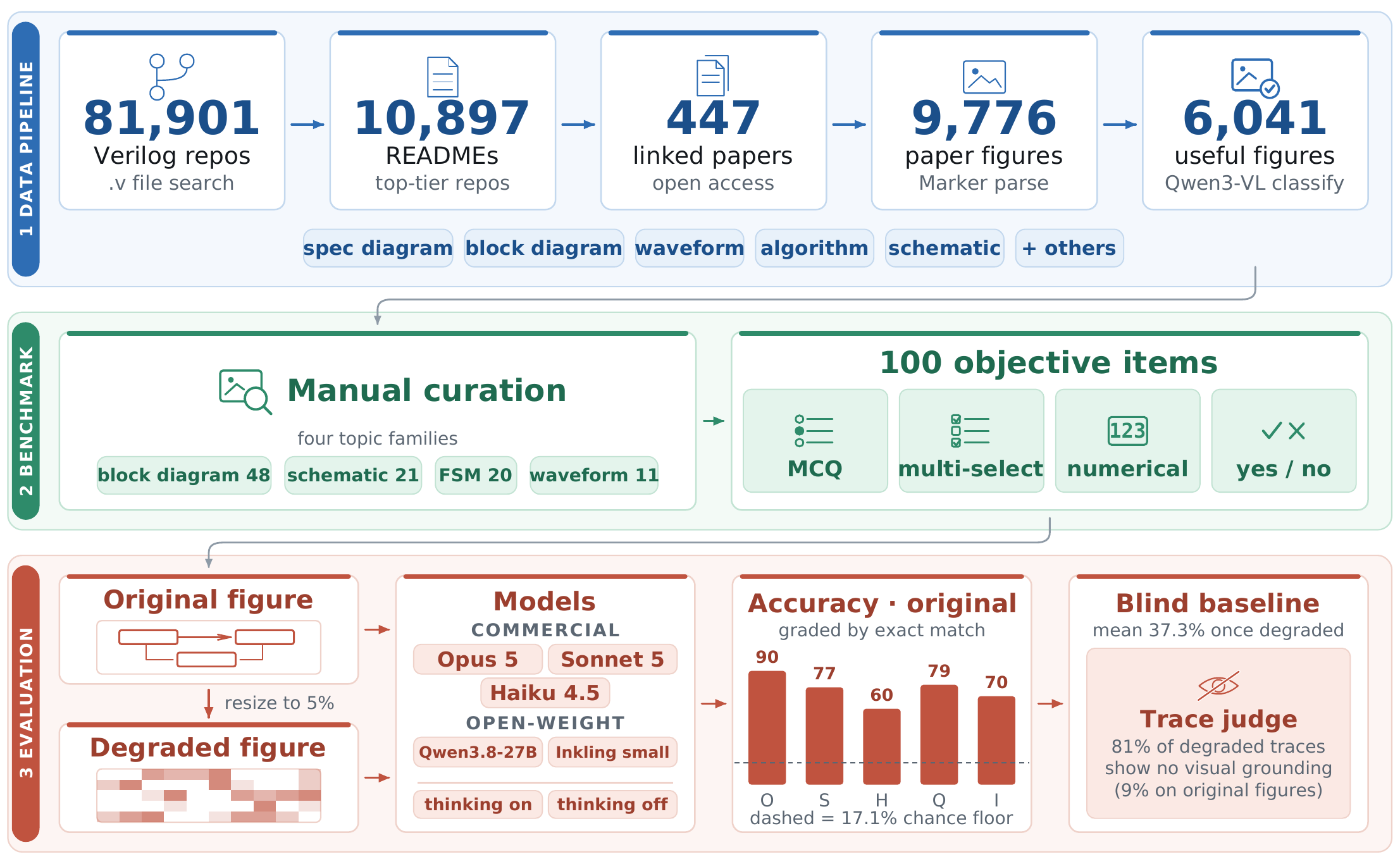}
    \caption{\textbf{SiliconEye end-to-end flow.} (1) Content of 81{,}901 Verilog repositories
was filtered to extract 9{,}776 figures, of which 6{,}041 are classified as design content and tagged by figure type. (2) Manual curation yields 100 objective items whose answers are visible only in the figure and verifiable against the source Verilog. (3) Every item is run against both the original figure and a 95\%-degraded copy; the degraded condition establishes a blind baseline, validated by a text-only judge that reads the reasoning traces and
confirms the model was guessing.
}
    \label{fig:overview}
\end{figure}

\section{Introduction}
\label{sec:intro}

Multi-modal models are increasingly used as assistants for digital design, but their hardware capabilities are still evaluated primarily through text-to-Verilog benchmarks ~\citep{verilogeval, cvdp}. This leaves an important part of engineering practice untested. Hardware specifications are visually dense: block diagrams define component interfaces and dataflow, finite-state-machine (FSM) diagrams encode control behavior, pinouts expose physical connectivity, and waveforms show timing relationships that may not be described in text completely. A model may therefore generate plausible RTL from text while failing to recover facts communicated only by a figure. Measuring this ability requires realistic images, figure-dependent questions, and semantically precise grading.

Recent multi-modal hardware benchmarks begin to address this gap, but each covers only part of it. TD-Interpreter~\cite{td_interpreter} concentrates on synthetically generated timing diagrams; Chang et al.~\cite{chang_mmverilog} evaluate a small collection of textbook-scale, author-drawn circuits; and MMCircuitEval~\cite{mmcircuiteval} draws largely from educational material and datasheets, with many responses scored using lexical similarity or an LLM judge. These resources are valuable, yet they do not directly test whether models can interpret the heterogeneous, visually complex figures found in real hardware research, while also providing objective answers grounded in an implementation.

We introduce \textbf{SiliconEye}, a multi-modal understanding benchmark curated from a dataset built from hardware-design publications whose implementations are available as open-source Verilog repositories. This pairing allows each item in the dataset to be triangulated using three sources: the figure, its explanation in the paper, and the reference RTL. The proposed benchmark offers questions relevant to digital design in four categories: 
{\em  exact-match multiple-choice, multi-select, numerical, or \yesno answers}, avoiding the ambiguity of free-form similarity grading.
We evaluate models of different levels of generic capabilities on this benchmark, in various reasoning settings. 
We additionally test with heavily degraded images as a blind-control condition to probe how much performance can arise from priors or answer-option cues rather than readable visual evidence. 
Across the 100-item benchmark, accuracy ranges from $55\%$ for a small model like Inkling with thinking disabled to $90\%$ for a frontier model like Opus 5 with thinking enabled. 
Error analysis reveals persistent perceptual failures in multiple ways. Models miscount repeated labels or transitions, confuse neighboring waveform traces, and follow long or visually crowded arrows to the wrong destination. SiliconEye therefore complements code-generation benchmarks by isolating a prerequisite capability--
extracting critical hardware implementation information embedded in visual specifications.


We release both the benchmark and the overall extracted corpus \footnote{\href{https://github.com/chip-forge/silicon-eye}{https://github.com/chip-forge/silicon-eye}} to support more realistic multi-modal training and evaluation, while noting that the public origin and current size of the dataset make it better suited to diagnostic comparisons than definitive model rankings (Section~\ref{sec:discussion}). To comply with applicable copyright restrictions, images are redacted from the released corpus. 

\section{Methodology}
\label{sec:method}

Figure~\ref{fig:overview} presents the overview of the SiliconEye pipeline.
The implementation details are presented in Appendix~\ref{app:pipeline} .

\textbf{Data pipeline and Benchmark construction}\label{sec:pipeline-benchmark}

The pipeline (Appendix~\ref{app:pipeline}) starts from a snapshot of 81{,}901 GitHub repositories related to hardware design identified by checking for Verilog files. After removing forks, restricted licensed repositories, and setting quality thresholds, we retrieve 10{,}897 READMEs. Regular-expression-based link extraction identifies 1{,}886 linked papers, of which 447 are available from open-access sources.

Marker, a document-layout parser built on Surya~\cite{surya}, extracts 9{,}776 figures successfully from 419 papers; Qwen3-VL identifies 6{,}041 as useful hardware-design figures and assigns coarse figure types. These tags organize the large candidate pool, enable targeted human review, and support coverage across the benchmark topics.

We then manually triage this pool and construct questions whose answers are visible in the figure but absent from the surrounding text. The four topic families emerged empirically as recurring categories that yielded clear, objectively gradable questions. The resulting benchmark contains 100 questions across block diagrams, schematics, FSMs and waveforms.

\textbf{Evaluation harness}\label{sec:evaluation-harness}

Each question is evaluated with its original figure and a 95\%-degraded counterpart while keeping the prompt and grading procedure fixed. Original-image accuracy measures multi-modal performance, whereas degraded-image accuracy provides a blind baseline for answering from priors, memorization, question cues, or chance.

We evaluate eleven variants from five model families with thinking enabled or disabled and grade responses by exact match. For responses with exposed reasoning, a text-only judge receives the question, ground truth, and reasoning trace--but not the image--and estimates whether the reasoning is visually grounded or guess-work. Full model and judge configurations are given in Appendix~\ref{app:models}.

\section{Results}
\label{sec:results}

\begin{figure}[t]
  \centering
  \includegraphics[width=\linewidth]{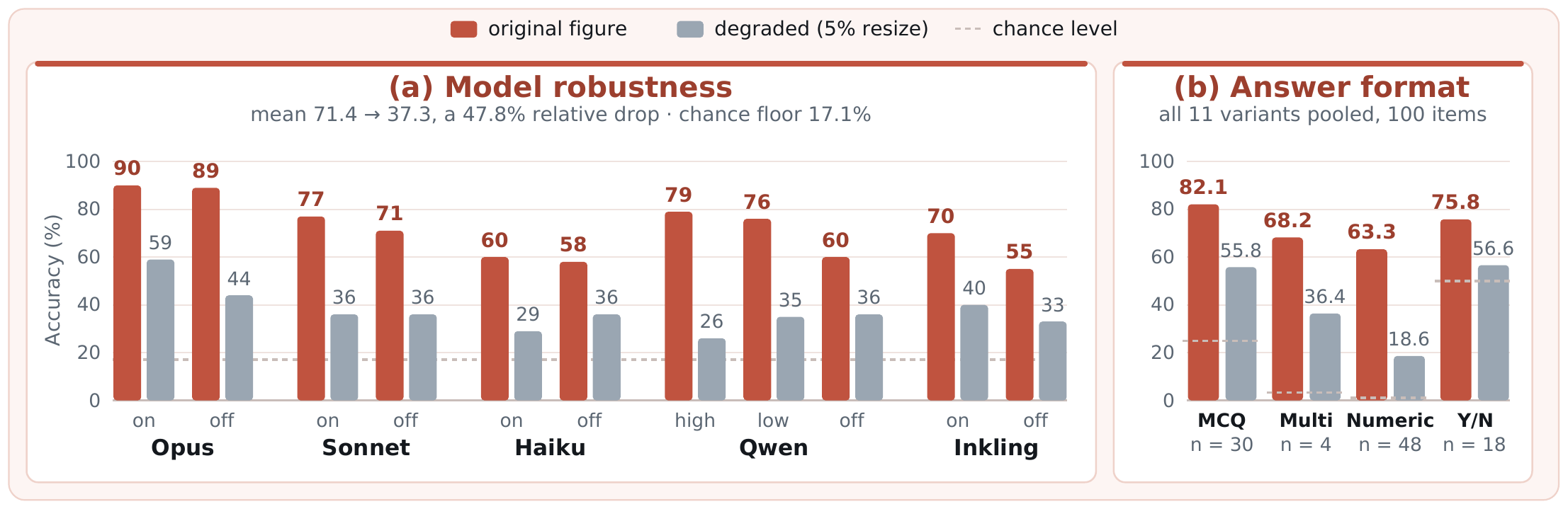}
\caption{\textbf{Effect of removing readable visual detail.} Red bars show accuracy with the original figures and grey bars show accuracy after degrading each figure to 5\% resolution. Panel~(a) reports all eleven model variants; panel~(b) pools results by answer format. Dashed lines mark the corresponding chance levels.}
\label{fig:degradation}
\end{figure}

We evaluate each of the eleven model variants under two matched conditions: an \emph{original-image condition}, in which the benchmark figure is presented at its native resolution, and a \emph{degraded-image condition}, in which the figure is downsampled to 5\% of its original width and height and then enlarged back to its original dimensions. This transformation removes most fine-grained visual information while leaving the question and answer options unchanged. In total, the evaluation contains 2{,}200 responses ($100$ items $\times$ $11$ variants $\times$ $2$ image conditions). Figure~\ref{fig:degradation} summarizes the accuracy change between the two conditions by model and answer format; complete numerical results are in Appendix~\ref{app:full_results}.

\textbf{Original-image accuracy and degradation robustness.} Accuracy with the original figures ranges from 55.0\% (Inkling-off) to 90.0\% (Opus5-on), against a 17.1\% format-weighted chance floor. Across variants, mean accuracy falls from 71.4\% with the original images to 37.3\% with the degraded images, a 34.1-point reduction. Opus5-on attains the highest degraded-image accuracy (59.0\%) and the smallest relative loss among reasoning-enabled models (34.4\%). Qwen-high shows the largest relative loss (67.1\%), falling from 79.0\% to 26.0\%; Qwen-off is substantially more robust, falling from 60.0\% to 36.0\%. Thus, reasoning can improve accuracy when figures are readable without guaranteeing robustness when visual evidence is removed.

\textbf{Answer format.} The degradation effect is concentrated in numerical questions: pooled accuracy falls from 63.3\% to 18.6\%, a 70.7\% relative reduction. MCQ accuracy falls from 82.1\% to 55.8\%, while yes/no accuracy falls only from 75.8\% to 56.6\%, close to its 50\% chance floor. This contrast suggests that the degraded-image condition preserves enough question and answer-option structure for recognition or elimination strategies, whereas exact counting and geometric tracing depend more directly on readable pixels. The complete model-by-format breakdown is reported in Table~\ref{tab:app_model_format}.

\textbf{Reasoning-trace judge.} Table~\ref{tab:judge_model_clean} reports the judge summary for the six reasoning-enabled variants in the original-image condition. Qwen-low has the highest mean judged grounding confidence (0.76), but lower task accuracy than Qwen-high and Opus5-on; confidence is therefore not a model-ranking proxy. Across all 530 usable original-image traces, 287 are judged grounded and reach 87\% accuracy, while 38 are confident-but-wrong. With degraded images, the same judge labels 409/502 traces blind and only 21 grounded, compared with 50/530 blind and 287 grounded with original images. This large migration toward the blind bucket is consistent with the intended removal of readable visual evidence. Full calibration and per-model judge results for both image conditions appear in Tables~\ref{tab:app_calibration}--\ref{tab:app_judge_rt5}.

\begin{table}[t]
  \caption{Per-model GLM judge summary in the original-image condition, pooled across the 100-item benchmark. Adaptive reasoning yields fewer exposed traces for Sonnet5-on and Opus5-on.}
  \label{tab:judge_model_clean}
  \centering
  \scriptsize
  \setlength{\tabcolsep}{3.2pt}
  \begin{tabular}{lrrrrrr}
    \toprule
    Model & $n$ & Mean & Median & Acc. & Conf. correct & Conf. wrong \\
    \midrule
    Opus5-on   & 96  & 0.66 & 0.85 & 89.6\% & 0.66 & 0.71 \\
    Sonnet5-on & 41  & 0.62 & 0.70 & 70.7\% & 0.62 & 0.62 \\
    Haiku-on   & 98  & 0.61 & 0.55 & 61.2\% & 0.68 & 0.49 \\
    Qwen-high  & 99  & 0.72 & 0.85 & 79.8\% & 0.77 & 0.54 \\
    Qwen-low   & 100 & 0.76 & 0.85 & 76.0\% & 0.79 & 0.67 \\
    Inkling-on & 96  & 0.54 & 0.47 & 69.8\% & 0.60 & 0.40 \\

    \bottomrule
  \end{tabular}
\end{table}




\section{Discussion and Future Work}
\label{sec:discussion}

The results reveal two broad trends: thinking generally improves accuracy, and larger frontier models outperform smaller variants. Yet even the strongest models struggle with hardware-specific visual conventions. They fail to follow long or crowded arrows in block diagrams, resolve small arrowheads in FSMs, and track individual signals in simple waveforms. General visual reasoning therefore does not yet transfer reliably to detailed hardware figures.

More concerningly, models often answer confidently without recovering the relevant visual evidence. Under degradation, question wording, answer choices, and hardware priors support substantial guessing even when the figure is barely readable. Reasoning traces also include plausible but unsupported labels, connections, and transitions. Such hallucinations are dangerous in hardware design, where one invented connection or missed timing edge can change behavior. Models must therefore become better grounded and acknowledge insufficient evidence.

\textbf{Contamination.} As the figures come from publicly indexed papers, some may have appeared in model pre-training. SiliconEye should therefore be interpreted as a diagnostic benchmark rather than a definitive ranking of models.

\textbf{Future work.} Only a small fraction of the extracted paper figures have been converted into benchmark items. Expanding the benchmark across more figure types, hardware domains, and levels of visual complexity will provide a more complete evaluation. The released figure--paper--RTL alignments can also support training models specifically for hardware-design image understanding and evaluating whether models can generate or reconstruct design images from textual design descriptions.

\begin{ack}
We gratefully acknowledge Google for partial support of this work.
\end{ack}

\small
\bibliographystyle{plainnat}
\bibliography{references}

\appendix

\section{Full Experimental Results}
\label{app:full_results}

Tables~\ref{tab:app_model_drop}--\ref{tab:app_judge_rt5} provide the numerical values underlying Figure~\ref{fig:degradation} and the complete format and judge breakdowns summarized in Section~\ref{sec:results}. All values are over the 100-item benchmark; calls that returned an API error or an empty response (7 of 2,200, all for Inkling-on) are counted as wrong.

\begin{table}[ht]
  \caption{Per-model accuracy with original and 5\%-resolution degraded images. Absolute change is in percentage points; relative drop is measured from original-image accuracy.}
  \label{tab:app_model_drop}
  \centering
  \footnotesize
  \begin{tabular}{lrrrr}
    \toprule
    Model & Original & Degraded & Abs. $\Delta$ & Rel. drop \\
    \midrule
    Opus5-on    & 90.0\% & 59.0\% & $-31.0$ & 34.4\% \\
    Opus5-off   & 89.0\% & 44.0\% & $-45.0$ & 50.6\% \\
    Sonnet5-on  & 77.0\% & 36.0\% & $-41.0$ & 53.2\% \\
    Sonnet5-off & 71.0\% & 36.0\% & $-35.0$ & 49.3\% \\
    Haiku-on    & 60.0\% & 29.0\% & $-31.0$ & 51.7\% \\
    Haiku-off   & 58.0\% & 36.0\% & $-22.0$ & 37.9\% \\
    Qwen-high   & 79.0\% & 26.0\% & $-53.0$ & 67.1\% \\
    Qwen-low    & 76.0\% & 35.0\% & $-41.0$ & 53.9\% \\
    Qwen-off    & 60.0\% & 36.0\% & $-24.0$ & 40.0\% \\
    Inkling-on  & 70.0\% & 40.0\% & $-30.0$ & 42.9\% \\
    Inkling-off & 55.0\% & 33.0\% & $-22.0$ & 40.0\% \\
    \midrule
    \textbf{Mean} & \textbf{71.4\%} & \textbf{37.3\%} & \textbf{$-34.1$} & \textbf{47.8\%} \\
    \bottomrule
  \end{tabular}
\end{table}

\begin{table}[h]
  \caption{Per-format accuracy pooled over all eleven model variants.}
  \label{tab:app_format}
  \centering
  \footnotesize
  \begin{tabular}{lrrrrrr}
    \toprule
    Format & $n$ & Chance & Original & Degraded & Abs. $\Delta$ & Rel. drop \\
    \midrule
    MCQ (4-option) & 30 & 25\% & 82.1\% & 55.8\% & $-26.4$ & 32.1\% \\
    Multi-select   & 4  & 3.3\% & 68.2\% & 36.4\% & $-31.8$ & 46.7\% \\
    Numerical      & 48 & $\sim$1\% & 63.3\% & 18.6\% & $-44.7$ & 70.7\% \\
    Yes/no         & 18 & 50\% & 75.8\% & 56.6\% & $-19.2$ & 25.3\% \\
    \bottomrule
  \end{tabular}
\end{table}

\begin{table}[p]
  \caption{Per-model and per-format accuracy, shown as original-image $\rightarrow$ degraded-image accuracy (absolute change in parentheses).}
  \label{tab:app_model_format}
  \centering
  \scriptsize
  \resizebox{\linewidth}{!}{%
  \begin{tabular}{lcccc}
    \toprule
    Model & MCQ & Multi-select & Numerical & Yes/no \\
    \midrule
    Opus5-on    & $93.3\!\rightarrow\!73.3$ ($-20.0$) & $100\!\rightarrow\!100$ ($0$) & $87.5\!\rightarrow\!37.5$ ($-50.0$) & $88.9\!\rightarrow\!83.3$ ($-5.6$) \\
    Opus5-off   & $93.3\!\rightarrow\!63.3$ ($-30.0$) & $100\!\rightarrow\!25.0$ ($-75.0$) & $85.4\!\rightarrow\!25.0$ ($-60.4$) & $88.9\!\rightarrow\!66.7$ ($-22.2$) \\
    Sonnet5-on  & $80.0\!\rightarrow\!56.7$ ($-23.3$) & $75.0\!\rightarrow\!25.0$ ($-50.0$) & $72.9\!\rightarrow\!18.8$ ($-54.2$) & $83.3\!\rightarrow\!50.0$ ($-33.3$) \\
    Sonnet5-off & $83.3\!\rightarrow\!50.0$ ($-33.3$) & $75.0\!\rightarrow\!25.0$ ($-50.0$) & $66.7\!\rightarrow\!16.7$ ($-50.0$) & $61.1\!\rightarrow\!66.7$ ($+5.6$) \\
    Haiku-on    & $76.7\!\rightarrow\!46.7$ ($-30.0$) & $75.0\!\rightarrow\!25.0$ ($-50.0$) & $41.7\!\rightarrow\!10.4$ ($-31.2$) & $77.8\!\rightarrow\!50.0$ ($-27.8$) \\
    Haiku-off   & $80.0\!\rightarrow\!56.7$ ($-23.3$) & $25.0\!\rightarrow\!25.0$ ($0$) & $41.7\!\rightarrow\!16.7$ ($-25.0$) & $72.2\!\rightarrow\!55.6$ ($-16.7$) \\
    Qwen-high   & $86.7\!\rightarrow\!46.7$ ($-40.0$) & $75.0\!\rightarrow\!25.0$ ($-50.0$) & $75.0\!\rightarrow\!4.2$ ($-70.8$) & $77.8\!\rightarrow\!50.0$ ($-27.8$) \\
    Qwen-low    & $86.7\!\rightarrow\!53.3$ ($-33.3$) & $75.0\!\rightarrow\!50.0$ ($-25.0$) & $70.8\!\rightarrow\!14.6$ ($-56.2$) & $72.2\!\rightarrow\!55.6$ ($-16.7$) \\
    Qwen-off    & $70.0\!\rightarrow\!60.0$ ($-10.0$) & $25.0\!\rightarrow\!25.0$ ($0$) & $52.1\!\rightarrow\!16.7$ ($-35.4$) & $72.2\!\rightarrow\!50.0$ ($-22.2$) \\
    Inkling-on  & $80.0\!\rightarrow\!56.7$ ($-23.3$) & $75.0\!\rightarrow\!25.0$ ($-50.0$) & $60.4\!\rightarrow\!25.0$ ($-35.4$) & $77.8\!\rightarrow\!55.6$ ($-22.2$) \\
    Inkling-off & $73.3\!\rightarrow\!50.0$ ($-23.3$) & $50.0\!\rightarrow\!50.0$ ($0$) & $41.7\!\rightarrow\!18.8$ ($-22.9$) & $61.1\!\rightarrow\!38.9$ ($-22.2$) \\
    \bottomrule
  \end{tabular}}
\end{table}

\begin{table}[p]
  \caption{GLM-judge calibration on reasoning traces from the original-image and degraded-image conditions. Values in the row labels are the bucket thresholds on judged grounding confidence.}
  \label{tab:app_calibration}
  \centering
  \footnotesize
  \begin{tabular}{lrrrrrrrr}
    \toprule
    & \multicolumn{4}{c}{Original images} & \multicolumn{4}{c}{Degraded images} \\
    \cmidrule(lr){2-5}\cmidrule(lr){6-9}
    Bucket & Correct & Wrong & Total & $P(c\mid b)$ & Correct & Wrong & Total & $P(c\mid b)$ \\
    \midrule
    Blind (0--0.25)       & 33  & 17 & 50  & 0.66 & 162 & 247 & 409 & 0.40 \\
    Partial (0.25--0.75)  & 115 & 78 & 193 & 0.60 & 16  & 56  & 72  & 0.22 \\
    Grounded (0.75--1.00) & 249 & 38 & 287 & 0.87 & 13  & 8   & 21  & 0.62 \\
    \bottomrule
  \end{tabular}
\end{table}

\begin{table}[p]
  \caption{Per-model GLM judge summary in the degraded-image condition. Sonnet5-on exposes only seven reasoning traces under degradation because of adaptive reasoning.}
  \label{tab:app_judge_rt5}
  \centering
  \footnotesize
  \begin{tabular}{lrrrrrr}
    \toprule
    Model & $n$ & Mean & Median & Acc. & Conf. correct & Conf. wrong \\
    \midrule
    Opus5-on   & 96  & 0.24 & 0.15 & 61.5\% & 0.25 & 0.22 \\
    Sonnet5-on & 7   & 0.48 & 0.35 & 28.6\% & 0.85 & 0.33 \\
    Haiku-on   & 100 & 0.16 & 0.12 & 29.0\% & 0.14 & 0.17 \\
    Qwen-high  & 99  & 0.21 & 0.15 & 26.3\% & 0.18 & 0.22 \\
    Qwen-low   & 100 & 0.24 & 0.15 & 35.0\% & 0.25 & 0.23 \\
    Inkling-on & 100 & 0.14 & 0.12 & 40.0\% & 0.13 & 0.14 \\
    \bottomrule
  \end{tabular}
\end{table}

\clearpage

\section{Related Work}
\label{app:related}

\begin{table}[h]
  \caption{Where SiliconEye sits among multi-modal hardware benchmarks.}
  \label{tab:related}
  \centering
  \footnotesize
  \setlength{\tabcolsep}{3pt}
  \renewcommand{\arraystretch}{1.1}
  \begin{tabular}{@{}
    >{\raggedright\arraybackslash}p{2.5cm}
    >{\raggedright\arraybackslash}p{1.5cm}
    >{\raggedright\arraybackslash}p{2.7cm}
    >{\raggedright\arraybackslash}p{2.4cm}
    >{\raggedright\arraybackslash}p{2.3cm}@{}}
    \toprule
    Benchmark & Scale & Image sources & Grading & Target users \\
    \midrule
    TD-Interpreter~\cite{td_interpreter}     & Unreported                     & Synthetic timing diagrams              & Free-form + BLEU        & Verification engineers \\
    Chang et al.~\cite{chang_mmverilog}      & 30 problems                    & Author-drawn textbook figures          & RTL simulation          & Students, educators    \\
    MMCircuitEval~\cite{mmcircuiteval}       & 3{,}614 QA                     & Textbooks, question banks, datasheets  & ROUGE / LLM judge       & Students, EDA educators \\
    \textbf{SiliconEye}                      & \textbf{100 QA (growing)}       & \textbf{Peer-reviewed papers + Verilog repos} & \textbf{Objective (MCQ / numeric / Y-N)} & \textbf{Hardware researchers} \\
    \bottomrule
  \end{tabular}
\end{table}

Text-only HDL benchmarks such as VerilogEval~\cite{verilogeval} and RTLLM~\cite{rtllm} evaluate whether models can produce Verilog from natural-language prompts but do not consume images. General multi-modal understanding benchmarks such as MMMU~\cite{mmmu} span many disciplines but contain few, if any, hardware-design figures. Three concurrent multi-modal hardware benchmarks share our target domain (Table~\ref{tab:related}). TD-Interpreter~\cite{td_interpreter} targets a single figure type (timing diagrams) and uses synthetic generation to fine-tune a 7B LLaVA model. Chang et al.~\cite{chang_mmverilog} construct a thirty-problem multi-modal benchmark of textbook-scale designs (FSMs, arithmetic, small logic) with author-drawn figures. MMCircuitEval~\cite{mmcircuiteval} assembles 3{,}614 QA pairs from textbooks, question banks, and datasheets; its items are largely descriptive and are graded either by ROUGE-style overlap or by an LLM-as-judge, both of which are known to correlate weakly with semantic correctness and to be sensitive to prompt phrasing and judge biases. SiliconEye differs from all three: figures are sourced from peer-reviewed research papers rather than synthesized or drawn; every figure has a paired open-source Verilog implementation; and every item is objectively gradable (exact-match MCQ, numeric, or \yesno), so accuracies reflect a model's ability to read the figure rather than an artifact of the grader.

\section{Data Pipeline (extended)}
\label{app:pipeline}

The pipeline is a sequence of resumable NDJSON-in / NDJSON-out scripts. \textbf{Stage 1--2:} 81{,}901 Verilog-primary repositories (September 2025 snapshot) are filtered by fork status and tiered by paper-signal keywords, stargazer count, and academic homepage URLs; 10{,}897 READMEs are fetched for the top two tiers via an asynchronous GitHub token pool. \textbf{Stage 3--4:} regex extraction over READMEs recovers 1{,}886 candidate paper links across 990 repositories, of which 447 open-access PDFs are downloaded (788 paywalled links are catalogued for a future institutional-proxy pass). \textbf{Stage 5:} the Marker document-layout transformer, built on Surya~\cite{surya}, extracts 9{,}776 figures across 419/447 papers and pairs each figure with its nearest ``Figure~N:''-style caption; a parallel stage extracts 12{,}320 in-README images from 2{,}718 repositories. \textbf{Stage 6:} three parallel enrichment passes score READMEs on five design-maturity categories (silicon, FPGA, formal, compliance, production), intersect the candidate universe with silicon-tapeout registries (Tiny Tapeout, efabless caravel, flagship organizations), and classify every figure with Qwen3-VL 235B (via OpenRouter, pinned to \texttt{parasail/fp8}). Classification succeeded on 9{,}770 / 9{,}776 figures (six network errors); 6{,}041 are labelled \texttt{is\_useful=true}, and the label is retained as metadata on every figure rather than used as a filter. Stage 7: packaging assigns SHA-256-prefix image identifiers, collapses byte-identical duplicates, and rolls up trust metadata per image. The released corpus\footnote{\url{https://github.com/rangacodes/SiliconEye}} contains the metadata for all 9,776 paper figures across 419 source documents (caption, page, crop rectangle, VLM figure-type label and description, referring repositories), 12,359 README-embedded image references across 2,530 repositories, and trust and silicon-registry roll-ups for 2,718 repositories. To comply with the source documents' copyright terms, no figure rasters are distributed; a script in the repository re-creates every image locally from the public source PDFs using the recorded page and crop coordinates.

\section{Model Variants and Judge Prompt}
\label{app:models}

All eleven variants are routed through OpenRouter at temperature 0 with \texttt{top\_p=1.0}. Qwen 235B is pinned to provider \texttt{parasail/fp8} with \texttt{allow\_fallbacks=false}; earlier unpinned runs exhibited a 33\% parse-error rate because OpenRouter routed to a degraded provider. The judge (\texttt{z-ai/glm-5.3-flash}, reasoning effort \texttt{low}) receives only the question text, the answer options, the ground-truth answer, and the model's reasoning trace; the image is deliberately withheld. It returns a confidence in $[0,1]$ (mapped to blind / partial / grounded) plus a one-sentence rationale. The design catches self-expressed guessing--traces that fall back on ``typical datasheet'' or ``usually this pin is''--without the judge needing to independently verify the visual claim.

\end{document}